\documentclass[a4paper]{spie}  

\usepackage{amsmath,amsfonts,amssymb}
\usepackage[english]{babel}
\usepackage{csquotes}
\usepackage{graphicx}
\usepackage{wrapfig}
\usepackage[colorlinks=true, allcolors=blue]{hyperref}

\newcommand{\arcsec}{\ensuremath{^{\prime\prime}}}
\newcommand{\elec}{\ensuremath{\text{e}^-}}

\title{TauFOS: Faint Object Spectrograph for the 2-Meter\\Alfred Jensch Telescope in Tautenburg, Germany}

\author[a]{H.-P. Doerr}
\author[a]{M. Ball}
\author[a]{E. Guenther}
\author[a]{F. Hoffmann}
\author[a]{M. Kehr}
\author[a]{T. Löwinger}
\author[a]{L. Maiwald}
\author[a]{R. Neubert}
\author[a]{S. Podleska}
\author[a]{H. Pruthvi}
\author[a]{V. Schaffenroth}
\author[a]{M. Sigwarth}
\author[a]{A. Tripathi}
\author[a]{M. Unseld}
\author[a]{J. Winkler}
\author[a]{M. Roth}

\affil[a]{Thüringer Landessternwarte, Sternwarte 5, 07778 Tautenburg, Germany}

\authorinfo{Further author information: Send correspondence to H.-P. Doerr, doerr@tls-tautenburg.de}

\begin{document} 
\maketitle

\begin{abstract}
The Tautenburg Faint Object Spectrograph (TauFOS) is a fibre fed, single object, low-resolution (R=2000) spectrograph for the blue wavelength range (370-540\,nm), recently commissioned at the 2-meter Alfred Jensch Telescope (AJT) of Thüringer Landessternwarte (TLS) near Tautenburg, Germany. The instrument is based on a custom made, efficient transmission grating, custom collimator and camera optics, and a sensitivity enhanced CCD detector. The frontend unit deployed to the Nasmyth port of the AJT includes a fast tip-tilt corrector to stabilize light injection into the instrument fibre. A second and a third fibre carry sky background and light from a Hg-Ar lamp for simultaneous calibration.

TauFOS in its current configuration achieves a calibration repeatability of about 3\,km/s and a sky to detector efficiency of about 7\% at 520\,nm under good seeing conditions, meeting the scientific requirements. The spectrograph is part of our ongoing efforts to adjust the AJT instrument suite to new science cases suitable for smaller telescopes.
It will initially be used for a spectroscopic survey of hot sub-dwarf binary Stars.

\end{abstract}


\noindent\rule{\textwidth}{1pt}
\noindent
Copyright 2026 Society of Photo-Optical Instrumentation Engineers (SPIE). One print or electronic copy may be made for personal use only. Systematic reproduction and distribution, duplication of any material in this publication for a fee or for commercial purposes, and modification of the contents of the publication are prohibited.

\noindent
Original publication:\\
H.-P. Doerr, M. Ball, E. Guenther, et al. "TauFOS: faint object spectrograph for the 2-meter Alfred Jensch Telescope in Tautenburg, Germany", Proc. SPIE 14149, Ground-based and Airborne Instrumentation for Astronomy XI, 141498W (21 Aug 2026); \url{https://doi.org/10.1117/12.3103531}\\
\noindent\rule{\textwidth}{1pt}

\section{Introduction}
\label{sec:intro}

As the focus of observational astronomy is shifting more and more towards large and very large telescopes, smaller observatories continue to play an important role in a diverse scientific landscape. This is particularly true for time-consuming or experimental observing programmes for which it is difficult or even impossible to obtain (sufficient) observing time at large telescopes. As there certainly is no lack of ideas for science with smaller telescopes, this is however also a great opportunity for these smaller observatories, where excellent science can be done when light collecting power is not of greatest concern. But this requires the availability of suitable, often very specialized, instrumentation with up to date specs and performance.
Spectrographs optimized for faint objects, with low to medium resolution and high efficiencies have been for decades, and still are, workhorse instruments at many observatories.\cite{1998Msngr..94....1A,2002PASJ...54..819K,2008Msngr.132...18S} Often implemented in versatile multi-mode configurations supporting spectroscopic as well as imaging and polarimetric modes, those instruments support a wealth of different science cases which however comes at at the price of increased monetary costs and complexity for operations and maintenance. This is a problem for small observatories with limited resources in funding and staff.

With the instrument presented in this contribution we aim to find some middle ground, that is, a simple and robust yet relatively progressive configuration at state of the art, which allows to execute the envisaged primary science cases with a really good performance, while (hopefully) still generic enough for broader use. The Tautenburg Faint Object Spectrograph (TauFOS) is the first instrument commissioned in a number of projects currently in development or refurbishment at Thüringer Landessternwarte (TLS), with the aim of adapting our observational capabilities to the changing needs and requirements of our staff scientists and close collaborators.

\subsection{Scientific background}

One important group of faint, blue stars are the hot subdwarfs of spectral type O and B, the stripped cores of red giants currently in the He-burning phase.
Single stellar evolution cannot explain the extreme mass-loss required on the red giant stars. Observations show that binary interaction is required to form most, if not all of them. Indeed more than two third of all hot subdwarf stars are in close binaries resulting either by stable or unstable mass transfer. Hence, these are ideal targets to study mass transfer in low-mass stars. About 10\% of all hot subdwarfs are found in binaries with M-dwarf main sequence or brown dwarf companions with orbital periods from one hour to 30 hours with radial velocity amplitudes of a few 10 km/s. Such short periods can only be explained by a phase of unstable mass-transfer. Thereby a common envelope around both stars are formed and friction in the envelope leads to a spiral-in of the companion. The orbital energy can be used to eject the envelope. This short-lived phase is still poorly understood, but interesting for several interesting phenomena, as e.g. the progenitors of SN Ia or any accreting binary system.
Our plan is to observe a sample of about 100 eclipsing post-common envelope systems with hot subdwarf primaries and M dwarf or brown dwarf companions to obtain the atmospheric and orbital parameters. Those results can be compared to theoretical models to constrain the important common envelope phase. 

\subsection{The Alfred Jensch Telescope}
\begin{wrapfigure}{r}{0.4\textwidth}
    \includegraphics[width=0.4\textwidth]{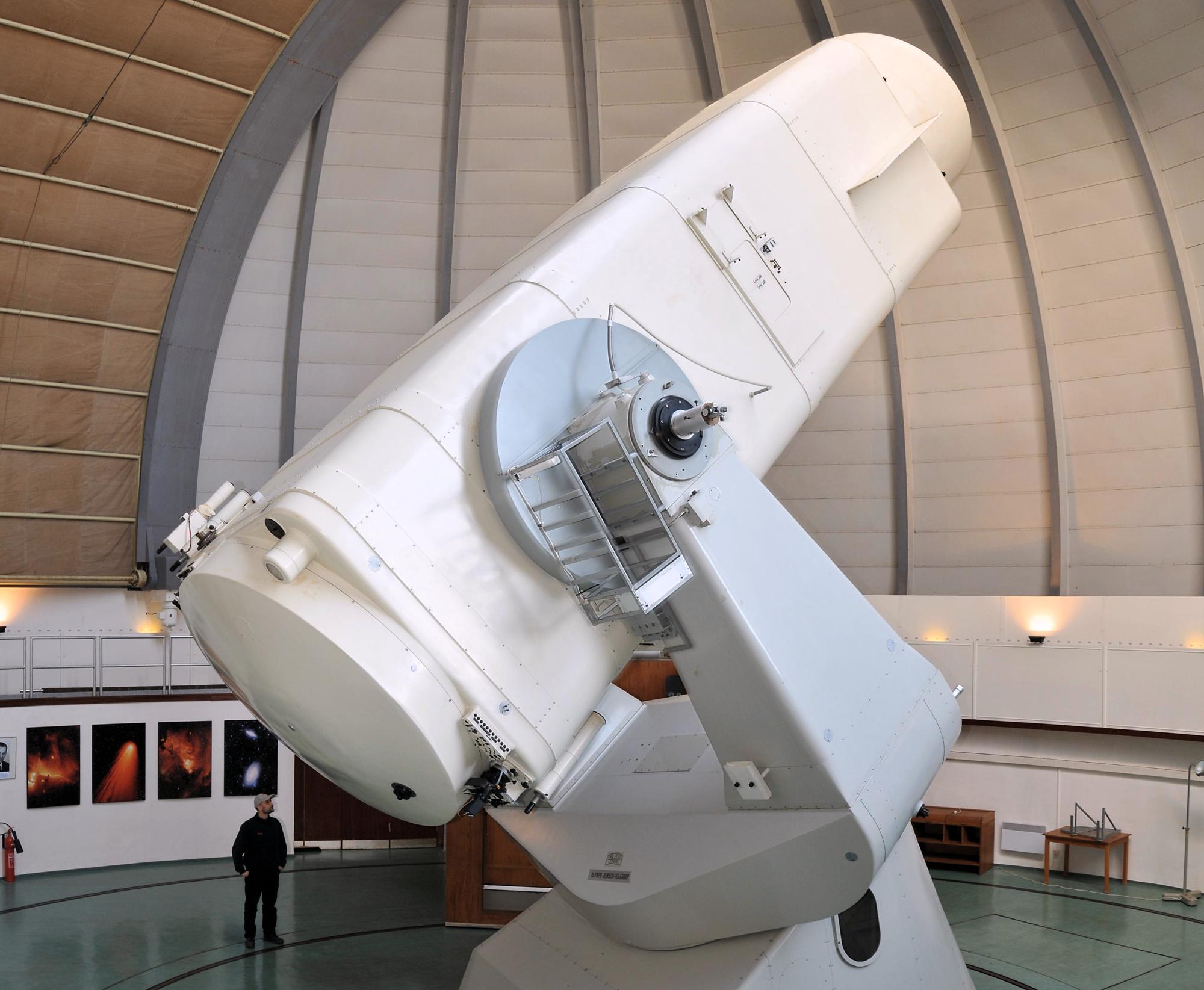}
    \caption{The 2-meter Alfred Jensch Telescope in Tautenburg.}
    \label{fig:ajtphoto}
\end{wrapfigure}
The Tautenburg 2-meter universal telescope, inaugurated in 1960 and later renamed to Alfred Jensch Telescope in honour of the lead engineer during design and construction, is basically a Schmidt telescope with a 2-metre spherical primary with a focal ratio of $f/2$ and a detachable 1.34\,m Schmidt corrector plate. But with the corrector removed, it can also be used in Coud\'e ($f/46$) configuration, feeding the high-resolution Coud\'e Ech\`elle Spectrograph (CES), and in Nasmyth configuration ($f/11$) which has been used for a low-resolution grism spectrograph/imager in the past.
The telescope with its peculiar square-shaped tube (Fig.~\ref{fig:ajtphoto}) is carried by a variant of the paralactic mount ("Stützmontierung" in German) where the hour axis is resting in a pressurized oil bearing, allowing for very precise and smooth positioning.

The AJT has been ever since, and still is, reconfigured between these modes in sync with moon phases. The photometric nights are used for wide field imaging with TAUKAM\cite{2016SPIE.9908E..4US}, the bright nights for spectroscopy in either Coud\'e or Nasmyth mode. The flexibility allowed by this approach however comes at the price of a substantial workload for the technical staff.
Despite its age, the AJT is a competitive 2-meter telescope and it is well maintained. The main limitations are related to the rather mediocre site, but the direct proximity to the institute is also a real benefit for instrument development which recently became again a field of increasing importance at TLS.

\section{The Instrument}

\subsection{General Considerations}

The scientific requirements for TauFOS were a wavelength coverage from the near ultra violet (NUV) at 370\,nm to 535\,nm or more so as to include as many as possible of the strong Balmer and Helium lines visible in very hot Stars of O and B spectral types, a resolving power of $R = \lambda/\delta\lambda \approx 2000$, a wavelength stability (or calibration repeatability) of about 1\,km/s, and, as a goal, an efficiency sufficient to reach a signal to noise ratio (SNR) of 30 in 30\,min on a $m_V=16$ target (about 5\% system transmission).

The wish for high throughput demands an instrument right at the Nasmyth focus. Yet, we opted for a fibre feed rather than a slit coupled instrument. Although this is probably not the best choice from a pure efficiency point of view, the benefits outweigh that drawback for the intended use as ra radial velocity spectrometer: 1) a generally more stable and repeatable instrument performance because of the scrambling properties of the fibres, 2) a relatively easy to implement simultaneous wavelength calibration via a dedicated fibre channel, 3) less constraints for the mechanical arrangement as the instrument can be placed detached from the telescope focus. We also intend to upgrade the CES with a fibre link at a later point so that the development of one multi-instrument frontend unit located at the Nasmyth port made sense.
Additional requirements came from the parameters of a CCD detector which has been readily available from a discontinued previous project, and the wish to re-use an excellent $f/3$ camera objective which has been used in the old Nasmyth spectrograph of the AJT.

\subsection{Spectrograph Design \& Configuration}

\begin{figure}
    \centering
    \includegraphics[width=0.52\linewidth]{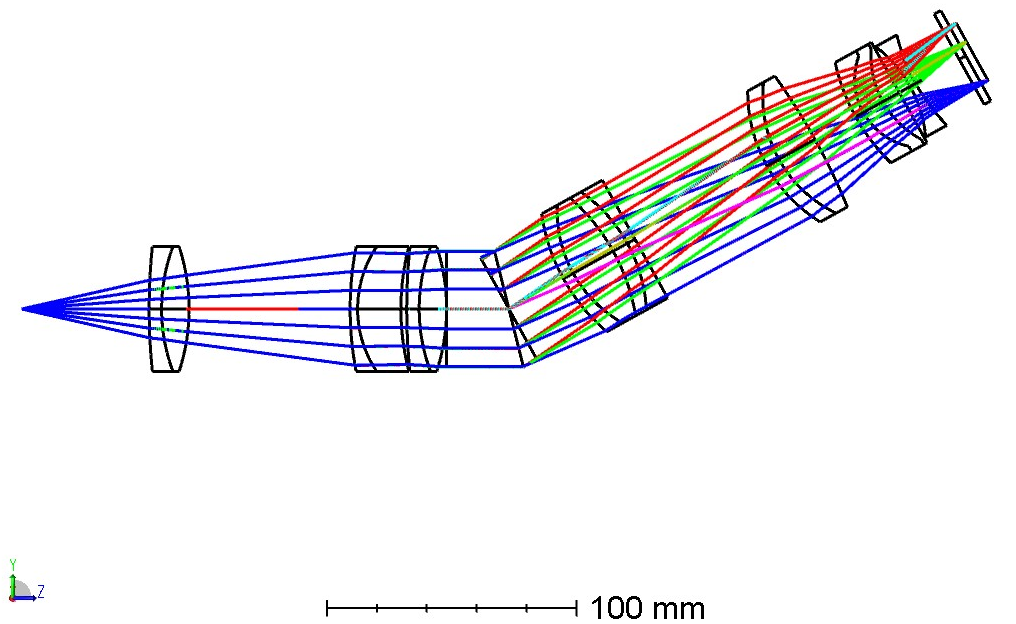}
    \includegraphics[width=0.47\linewidth]{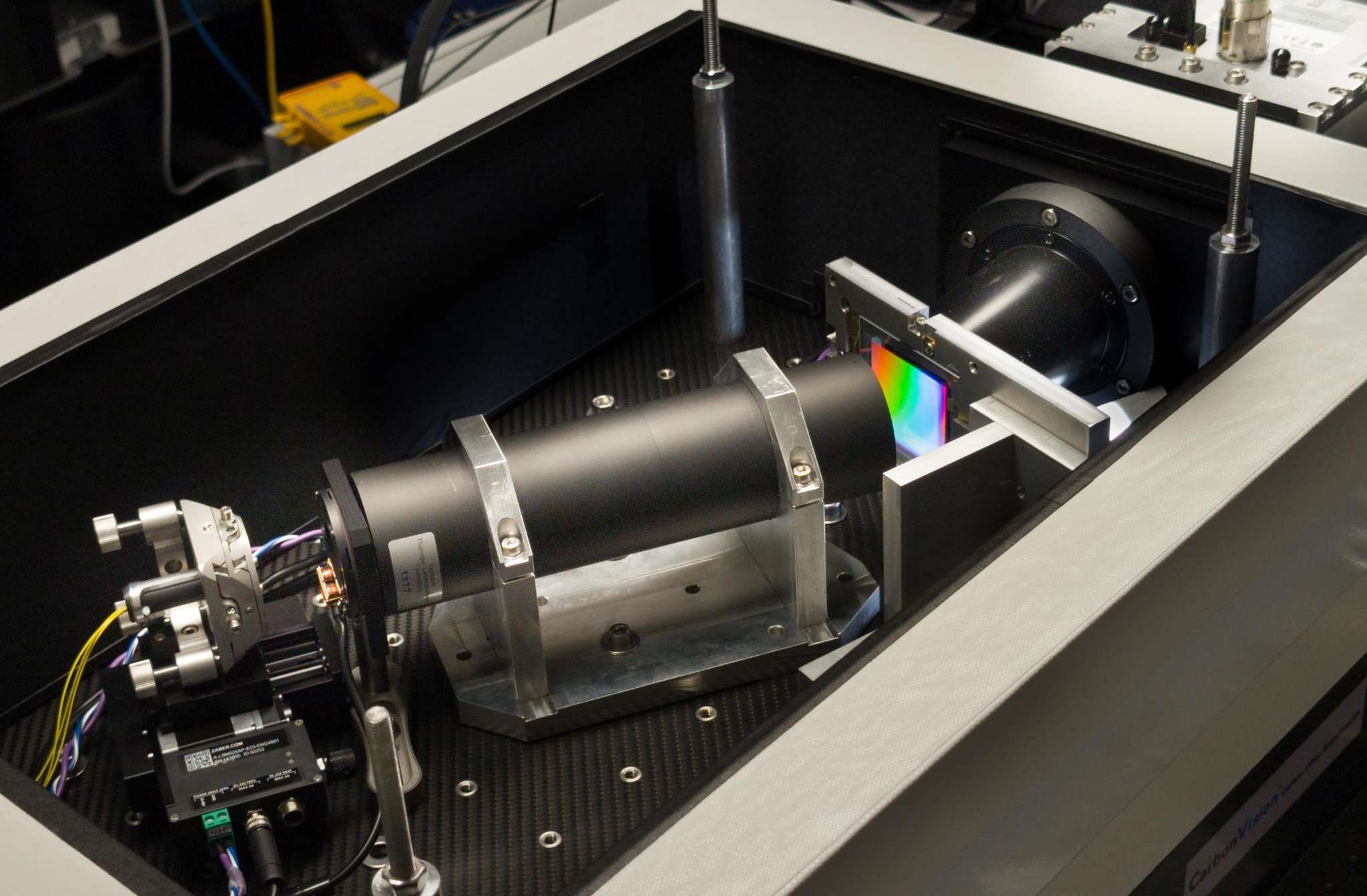}
    \caption{Ray diagram of the optical design (left) and photograph of the spectrograph fully assembled in the lab (right)}
    \label{fig:taufos-layout}
\end{figure}

The optical configuration is laid out in Fig.~\ref{fig:taufos-layout}. The light enters from the fibre (50\textmu{}m core, numerical aperture $\text{NA}=0.22$) and passes a mechanical shutter right before the collimator lens ($f=106$\,mm, $f/2.3$). The mechanical axes of the collimator and camera objective are at an angle of 26\textdegree{} with the grating placed in between, at an angle of 13\textdegree{}. The camera objective images the fibre onto the detector, with a focal length of $f_\text{cam}=134.5$\,mm, at $f/3$.
While the fibres native NA of $0.22$ corresponds to $f/2.3$, and the system is designed for that, the effective focal ratio depends on the properties of the cone of light launched into the fibre, and is about $f/2.5$ in our current setup.

\subsubsection{Grating}
After much consideration, we have decided to base the instrument on a surface relief transmission grating (SRG) because, at a similar peak efficiency, the transmission curve of a SRG is broader than that of a volume phase holographic (VPH) grating, and much better than that of conventional grisms. This relatively new type of grating, which is made from from a single piece of glass with an etching process, is common in telecommunication but has so far seen little use in astronomy.

\begin{figure}
\centering
    \includegraphics[width=0.32\linewidth]{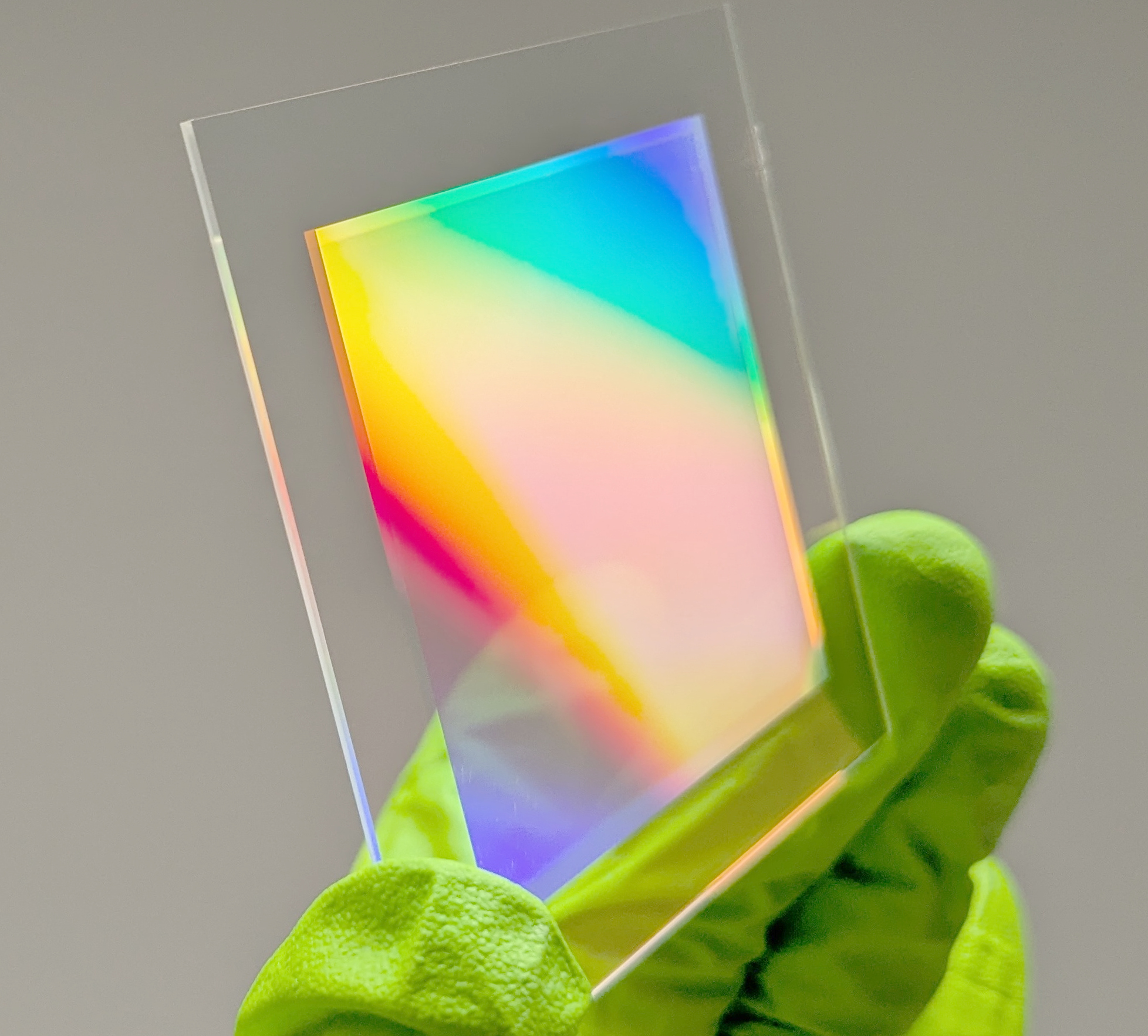}
    \hspace{1cm}
    \includegraphics[width=0.48\linewidth]{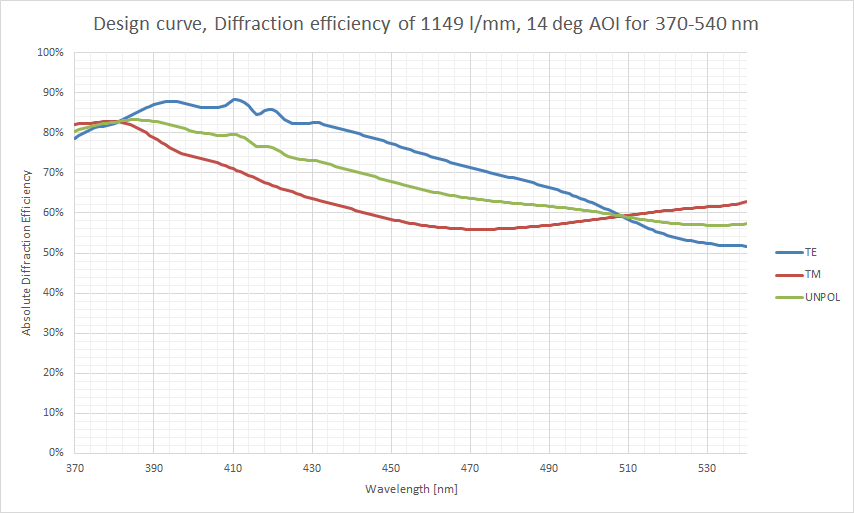}
    \caption{Photograph of the of TauFOS' transmission grating (left). As-designed grating performance (right; curtesy of Ibsen Photonics).}
    \label{fig:tgrating-calc}
\end{figure}

The grating, custom made according to our specifications by Ibsen Photonics, Denmark, has as a rule density of 1149.4\,$\text{lines}/\text{mm}$ and a ruled area of $50\times50$\,mm. The specific grating design  has been the result of an optimization with a merit function that favours the performance in the NUV over that in the green and yields a transmission of 80\% at 370\,nm dropping to 55\% at 540%
\footnote{According to the manufacturer, much higher efficiencies in excess of 90\% could have been reached; however only at a much higher dispersion which in our case would have reduced the spectral bandwidth covered by the detector to an unacceptable narrow range.}.
The modelled grating performance is display in Fig.~\ref{fig:tgrating-calc}.  
It has been verified by the manufacturer at 370\,nm and 540\,nm and also by our own measurements at 524\,nm.

\subsubsection{Detector}

The CCD camera (Andor iKon-L 936) uses a sensor with $2048\times2048$ pixels at 13.5\,\textmu{}m pitch. The CCD is a deep depletion sensor with a wide-band AR coating (BEX2-DD), reaching a fairly good quantum efficiency (QE) of about 55\% at 370\,nm and about 90\% at 550\,nm. The disadvantage of a deep depletion sensor is its drastically increased dark current which requires a much deeper cooling than standard sensors. For our application, where the spectrum of the fibre-slit is expected so spread across about 12\,pixels (with the second generation fibre run, see below), the specified dark current of 0.002\,\elec/pixel/sec is marginally adequate as noise of the accumulated dark electrons will reach the regime of the read noise of the detector in binned mode ($\sim5\,\elec$) after about 20\,min of exposure. The detector is currently operated with air cooling at -80\textdegree{C but we are exploring options for water cooling (which is more complicated at the Nasmtyh port) so as to achieve a cooling temperature of -100\textdegree{}C.

\subsubsection{Focus Mechanism}

To keep the mechanical design simple, the only moving part of TauFOS is a motorized linear stage for focusing the fibre slit onto the detector. Finding the best focus is achieved by either minimizing the fitted width of spectral lines of the calibration lamp, or by maximizing the line spread function at mid-frequencies derived from the tracks of the flat field lamp on the sensor. Both methods agree well within the depth of focus.

\subsubsection{Structure \& Enclosure}

The shallow depth of focus (about 10\,\textmu{}m at 370\,nm) resulting from the fast $f/2.5$ beam  makes the focus very sensitive to thermal expansion. As the instrument is exposed to sometimes severe night-to-night temperature variations and is not actively temperature stabilized, it was decided to mount the components on a carbon fibre optical bench which has a thermal expansion about ten times lower than aluminium or steel. An enclosure with good insulating properties made from a fiberglass composite sandwich helps to passively dampen the outside temperature variations.

\subsection{Telescope Frontend}

We are ultimately planning to deploy a frontend unit at the primary focus of the telescope to maximize the throughput. But in order to build up the required know how and experience, we have decided for a provisional breadboard setup at the Nasmyth port of the telescope first. The frontend in its current form includes acquisition camera, image stabilization system, and the actual fibre injection unit. We are using a combination of a slow tip-tilt (STTM) mirror with a comparably wide range to compensate for a beam wobble at the Namyth port, and fast tip-tilt mirror (FTTM; $\pm 5\arcsec$ range) to correct for residual guiding errors, wind induced shaking and seeing.

\subsubsection{Optical Layout}
The frontend includes two telecentric 1:1 relays ($4\times f=100$\,mm lenses) which transfer the Nasmyth focus (F1; $f/10.9$) to the fibres, producing the two pupil images on the STTM and FTTM on the way. An annotated photograph of the configuration is displayed in Fig.~\ref{fig:frontend}. The collimating lens of the first re-imager is mounted on a motorized linear stage for focusing. For alignment, a pinhole can be inserted into the F1 which defines the position of the optical axis. In the second relay, a plate beam splitter directs about 5\% of the white light toward the acquisition camera before the light is injected into the science fibre at $f/3$.
\begin{figure}
    \centering
    \includegraphics[width=0.6\linewidth]{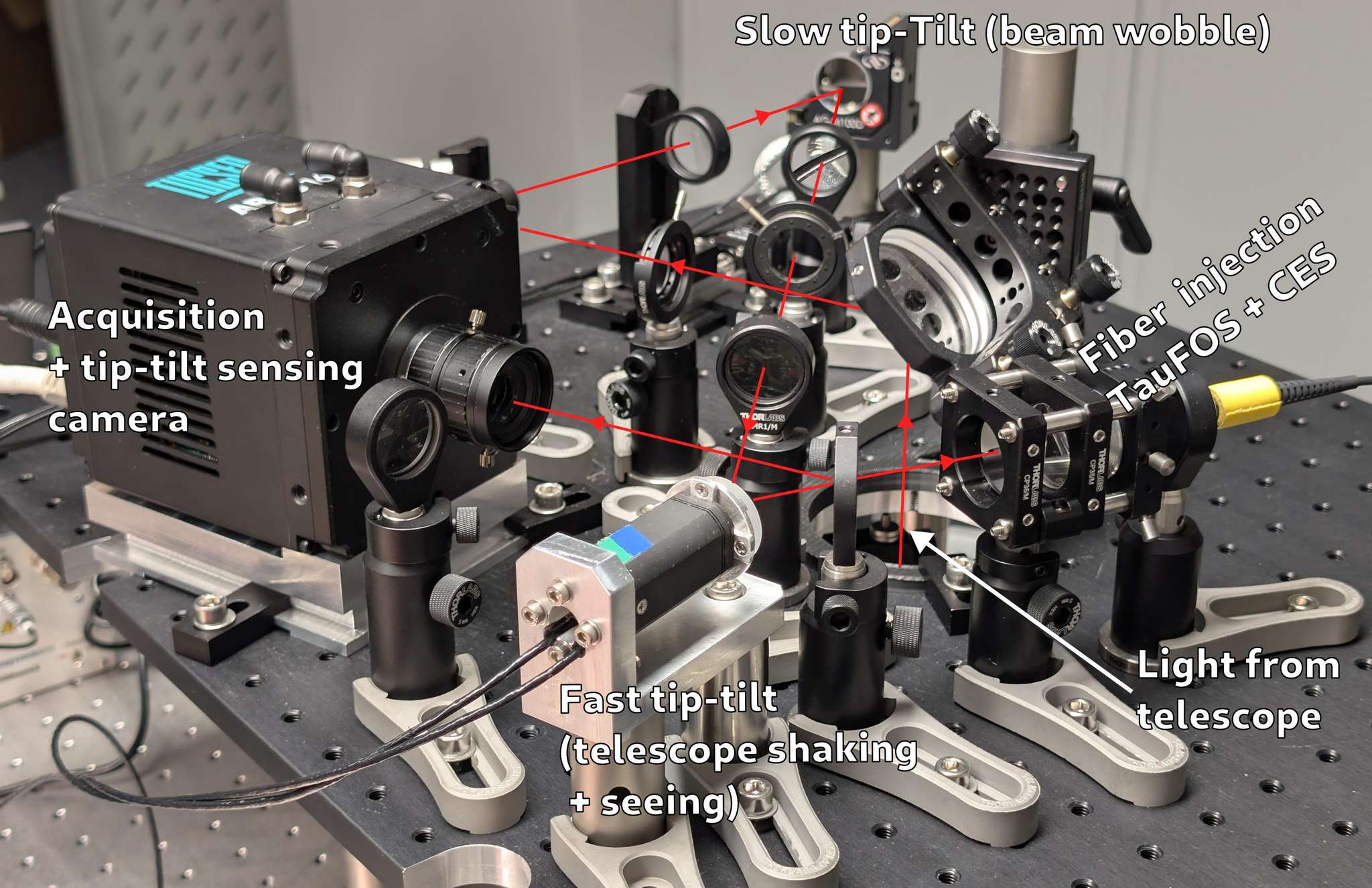}
    \includegraphics[width=0.39\linewidth]{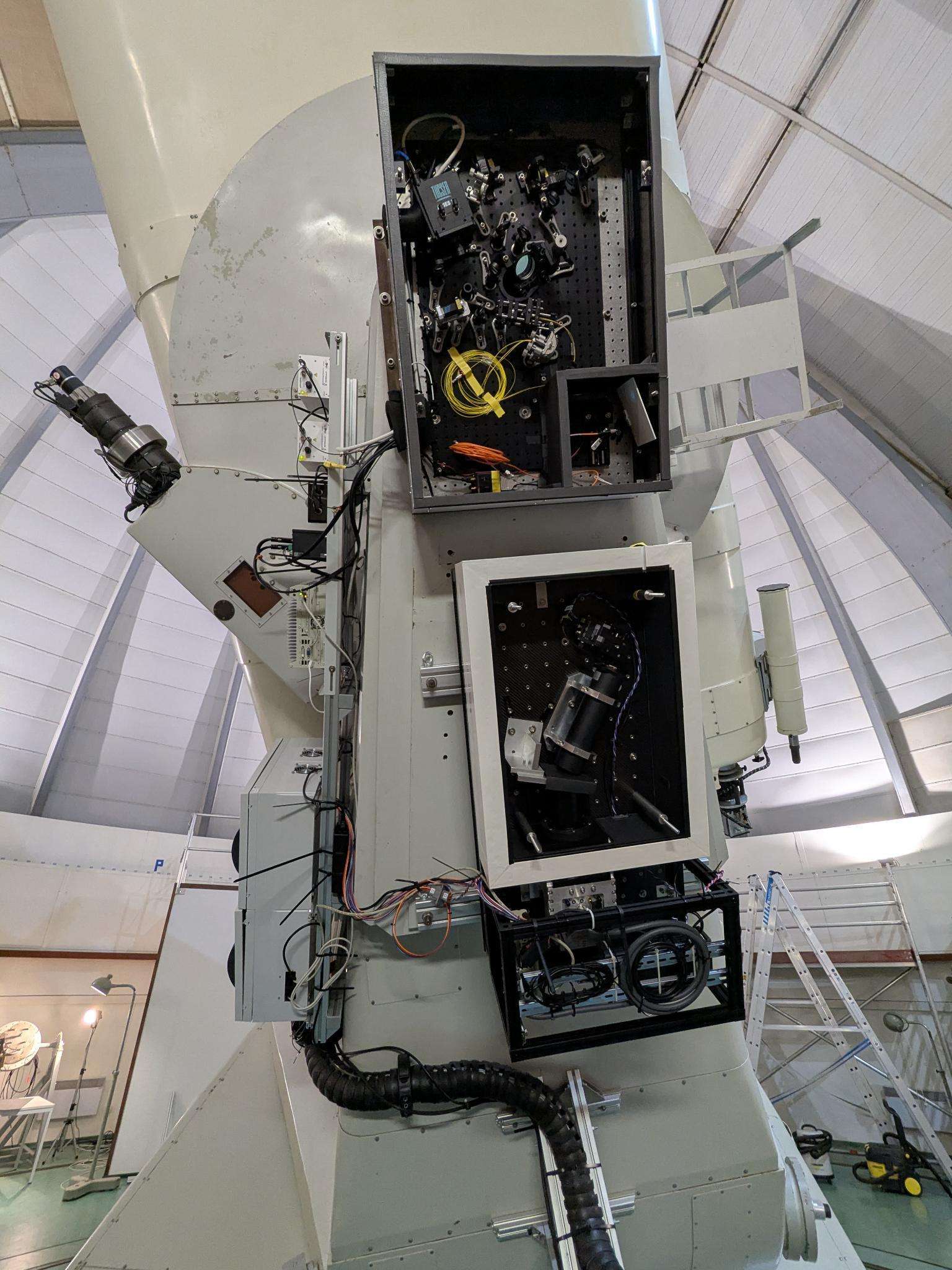}

    \caption{Annotated photograph of the frontend optical package during lab tests (left), spectrograph and frontend deployed to the AJT Nasmyth focus (right).}
    \label{fig:frontend}
\end{figure}
    
All mirrors in the frontend are coated with a ultra-broadband high-reflectivity coating with $>99\%$ (350-700\,nm) to minimize losses. The lenses are commercial broadband doublets designed for the near UV to VIS range, but we have to assume considerably worse transmission in the UV than in the visible. Given the  prototype status of the frontend, we found that an acceptable compromise over costly custom lenses.

\subsubsection{Acquisition Camera and Image Stabilization}

The advantage of our configuration (see above) over the frequently used reflective system, where the science fibre is glued into a mirror which reflects the halo of the star towards the acquisition camera, are the unobscured image which is easier to process, and the easier making of the fibre adapter. The loss of light (5\%) is deemed acceptable because it allows an equal tracking performance regardless of the seeing, whereas the mirror approach leaves lesser light for guiding the better the seeing is, when tracking performance matter most.

The position of the fibre on the acquisition camera is calibrated with the F1 pinhole. With the telescope pointing to the flat field screen inside the dome, the image of the pinhole is stepped across the anticipated position of the fibre with the FTTM, and the position where the spectrum camera registers the highest intensity is stored as the new set position for the tracking algorithm. We have observed a small variation (up to 2 pixels, about~$1\arcsec$) of the reference point in y-direction (pitch) which appears to be related to the hour angle of the telescope pointing.

The acquisition camera of the frontend uses an ultra low noise CMOS sensor (Tucsen Aries 16). The camera is operated clipped to a region of interest of $128\times 128$ pixels ($64\arcsec\times 64\arcsec$) which allows for a frame rate of up to 100\,Hz in the ultra-low noise mode and 200\,Hz in standard mode.

\subsection{Fibre Run}

\begin{wrapfigure}{r}{0.4\textwidth}
    \includegraphics[width=.4\textwidth]{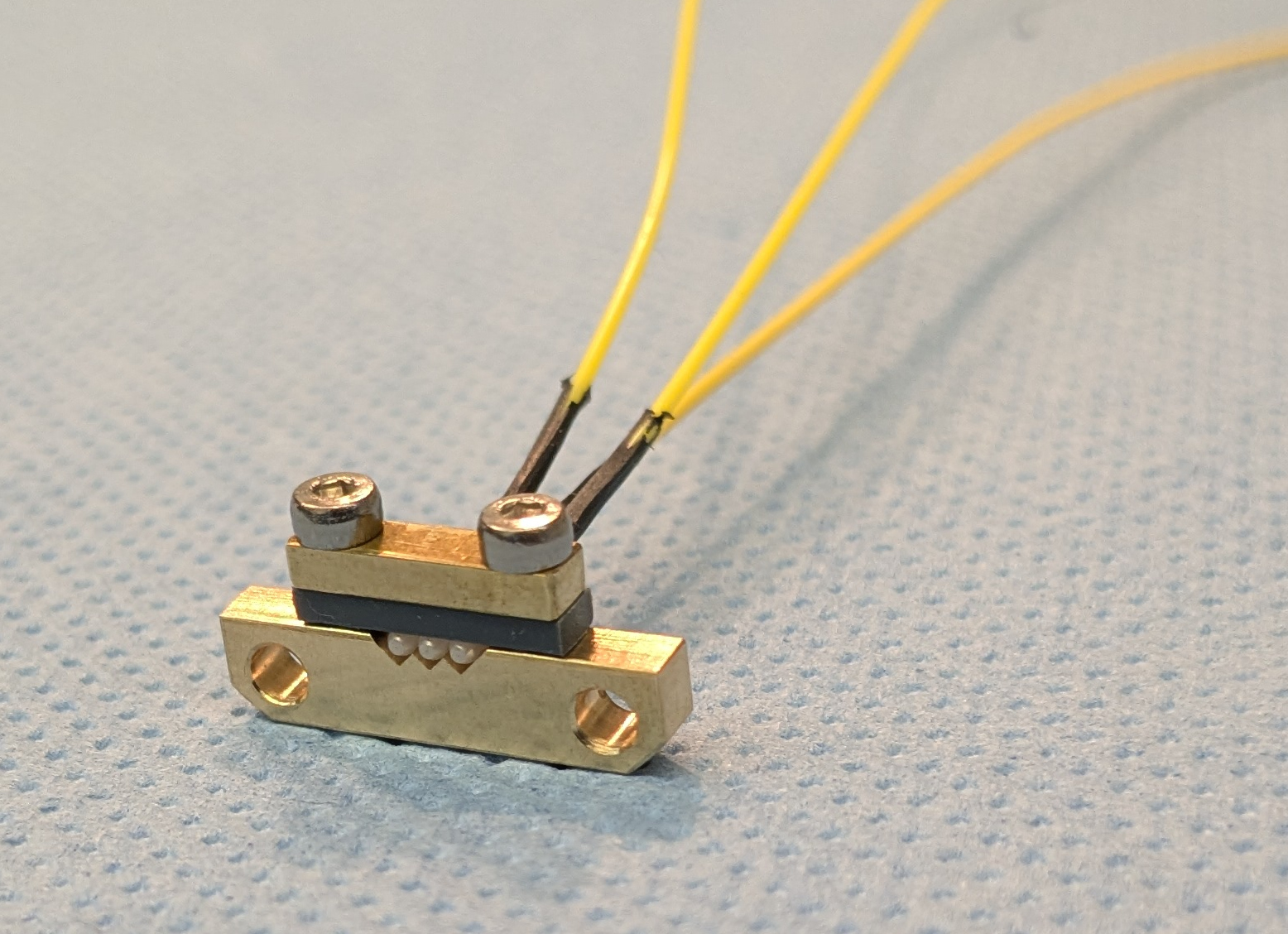}
    \caption{Provisional fibre ribbon with the sky, objet and calibration fibres aligned in V-grooves.}
    \label{fig:fibreribbon}
\end{wrapfigure}

It has been decided to deploy the instrument for first light with a preliminary fibre run based on commercial UV-grade fibres with a core diameter of $50$\,\textmu{}m and a NA of $0.22$. Optical fibres generally do not maintain the focal ratio of the input side at the exit side (focal ratio degradation; FRD)\cite{1988ASPC....3...26R,2006SPIE.6269E..5OA}, but FRD is actually very little at fast input beams leaving enough margin in our case with an injection at $f/3$ and a collimator which accepts a beam as fast as $f/2.3$.

The image scale at the $f/3$ fibre focus is $\approx 34.2\arcsec/\text{mm}$, resulting in a FOV of the fibre of $1.7\arcsec$ on sky. This happens to align with the median seeing at our site. The resolving power of the spectrograph is reduced as the $R=2000$ requirement demands a slit width of $\approx 30$\,\textmu{}m. This limitation was deemed acceptable for the first season of operation and gives us time to develop a more involved fibre run. 

The three TauFOS fibres (object, sky, calibration) were ordered from Thorlabs with a termination in 1.5\,mm ceramic ferrules on both ends. These ferules are aligned with V-grooves machined in a small piece of brass which is placed in a kinematic mount for alignment (Fig.~\ref{fig:fibreribbon}). To limit the (considerable) damping of the fibres at 370\,nm to the absolute minimum, the fibres are only three metres long.

\subsection{Calibration Unit}

The calibration unit currently just consists of an Hg-Ar pencil lamp launched into the calibration fibre from the diffuse reflection off a matte screen. The intensity of the lamp is adjusted with a gradual neutral density filter on a motorized stage. The unit will be amended with a dedicated flat field lamp fed to the F1 with a fibre and also with a second fibre to F1 which will allow to illuminate the sky and object fibres with calibration light so as to allow characterization of differential drifts between the object and calibration fibres.

Unfortunately, only two strong Hg lines are covered by the spectral range of TauFOS, which is not sufficient to derive a non-linear wavelength solution. Our approach here is to derive a \enquote{master} wavelength solution from a science spectrum. As temperature drifts and mechanical bending do not change the shape of the wavelength solution, but only shift it, the master solution is valid for any observation after correction for the zero point which can be obtained from the two Hg lines of the calibration channel.

\subsection{Control System}

\subsubsection{Electronics Box}
The E-Box contains the power supplies with voltages of 12, 24, and 48 Volts for the components of the instrument electronics. Some regular 240\,V outlets are available for ad hoc setups. All outlets are remote switchable via a web/REST interface which we use to switch the calibration lamps etc.
A second box hosts the proximity electronics for the instrument, e.g. motor controllers, the high-voltage amplifiers for the Piezos of the FTTM and other components that require short cable connections to the instruments.

\subsubsection{Computers}
The two control computers for TauFOS and the frontend are passively cooled, industry grade compact boxes with sufficient communication ports for the components, mechanism controllers etc. While a low-power (6W) CPU is sufficient for the TauFOS computer, we have picked a more powerful CPU (30W class) for the frontend which has to process the camera data in real time with little latency, run the observing software, mechanism controllers etc. The box has two PCI-express slots which are required for the framegrabber board for the acquisition camera and the digital to analogue converter (DAC) board providing the control signals to the FTTM amplifiers.

\subsubsection{Software}

\paragraph{Spectrograph}
The acquisition software for the spectrum camera is readily based on an in-house developed framework for telescope/instrument operations and closely related to the software for the CES. This is important to keep the learning curve for the staff observers low. The graphical user interface exposes only essential parameters such as exposure time and a mode selector (e.g. flat, calibration, science) to the user. Data is written in FITS files with all the available meta data provided by the telescope system (object name, telescope position, environmental parameters etc).

\paragraph{Image Stabilization}

The image stabilization is operated with a custom \verb$C++$ program controlling the camera and interfacing the DAC board to command the piezo-driven FTTM. 
After the Star is placed manually within the active guiding region, the PID control loop can be closed and keeps the Star centred on the defined setpoint position.
The centroiding algorithms extracts the averaged intensity profiles separately for x/x direction within a narrow range around the setpoint and fits a Gaussian to the data to derive the exact location of the maximum intensity.
The observer is informed about the status of the image stabilization with the display of running averages of the mean and RMS values of the displacement of the FTTM for both axes, as well as with the measured FWHM of the star which is a direct measurement of the actual seeing.

\section{Lab Tests}

\subsection{Throughput}

The efficiency of the entire optical train (except for the telescope) has been measured at 524\,nm in the lab with a green laser and a power meter. To this end, the frontend has been fed with a $f/11$ beam mimicing the telescope input. Starting from the simulated Nasymth focus, we have measured the following efficiencies: frontend (Nasmyth to before fibre): 75\%. Fibre run: 80\%, including 8\% of Fresnel losses at the fibre facets to which no anti reflection coating has been applied. Spectrograph (after fibre to detector: 50\%).
The total instrument efficiency, including the frontend, fibre run and the spectrograph at 520\,nm is then about 30\% which we regard as good and which still leaves room for optimization with a future upgrade of the frontend.

\subsection{Resolution}

The spectral resolution has been characterized by fitting Gaussian profiles to the emission line of the calibration lamp. For the line at 430\,nm we obtain a FWHM of $\delta\lambda_{430}=3.1$\AA{} at a samping of 0.84\,\AA/pixel, and resolving power of $R_{430}=1380$.
The theoretical resolution is obtained when considering the effective width of the round fibre core ($w_\text{eff}=r_\text{core}\pi/2$) projected on the detector, multiplied with the reciprocal linear dispersion of the spectrograph. The result is practically identical to the measured values, also indicating the excellent optical performance of the system.

\section{On-Sky Performance \& Discussion}

Frontend and Spectrograph have been deployed to the telescope in late April 2026 at the beginning of a two weeks long commissioning campaign. The weather conditions have been fortunate and data with good quality could be recorded already in the first night. 

\subsection{Image Stabilization}

The PID parameters have been adjusted following standard procedures and several optimizations and safe guards were implemented in the algorithm to make it more robust and to deactivate it automatically when a problem is detected (TT out of range, dome closes etc).

We have not systematically characterized the efficiency (damping as a function of frequency) of the tip-tilt system yet. But the FTTM has locked stably at targets of $m_V=13$ at 10\,Hz loop frequency with RMS position errors of fractions of an arc second. This suggest a loop frequency of 0.5\,Hz at $m_V=16$ which is probably good enough to correct guiding errors.
Whether the system can be operated in a meaningful way with substantially fainter targets remains to be verified.

\subsection{Efficiency}

We have observed sky-to-detector  efficiencies in V-band (at 540\,nm) of about 7\% in episodes of the best seeing encountered so far ($<2\arcsec$), with typical values in the 2-5\% range. While these numbers might appear rather low, the peak transmission is actually better than we had anticipated and there is room for substantial improvement with future upgrades. 
The upcoming prime focus frontend unit which is currently in development will increase efficiency by approximately a factor of two (fewer and better lenses, no secondary and tertiary telescope mirrors). Combined with a new fibre run with a larger FOV on sky ($2.3\arcsec$), a peak sky to detector efficiency of 20\% in V-band seems achievable. Of course, these numbers refer to the V-band and transmission in the B and U bands is considerably lower, where atmospheric transmission and detector efficiency are rapidly dropping. We have not attempted to quantify the blue efficiency as of yet.

\subsection{Limiting Magnitude}

Assuming an efficiency of 5\%, a coveted SNR of~7 per wavelength bin, an exposure time of 60\,min, and all noise sources factored in (photon noise, dark noise, read noise, sky background of $m_V=20.5$  in the darkest photometric nights, we may derive a theoretical limiting magnitude of $m_{V,\text{lim}}=19.3$. We have not yet attempted to explore the limit experimentally as the commissioning campaign had been scheduled in a period with bright nights.

\subsection{Wavelength Calibration Repeatability}

We have recorded a six hours long time series of the  radial velocity (RV) standard Star HD125306 with simultaneous Hg calibration in the night of May 2, 2026. The drift of the Star was measured from just fitting the H-beta line at 486\,nm. The drift of the instrument was measured from fitting the position of the Hg line at 435\,nm. Both drift curves and the residuals are displayed in Fig.~\ref{fig:drift}. As both measurements are rather noisy and the residuals show a clear trend, we fitted a polynomial to the residuals which shows a peak to valley deviation of about 3.1\,km/s. We regard this number as a good estimate for the typical calibration repeatability. The clearly systematic differential drift of the Star and Calibration spectra is likely caused by a (small) instability of the fibre injection which we found to be correlated with the hour angle of the telescope pointing.
\begin{figure}
    \centering
    \includegraphics[width=0.75\linewidth]{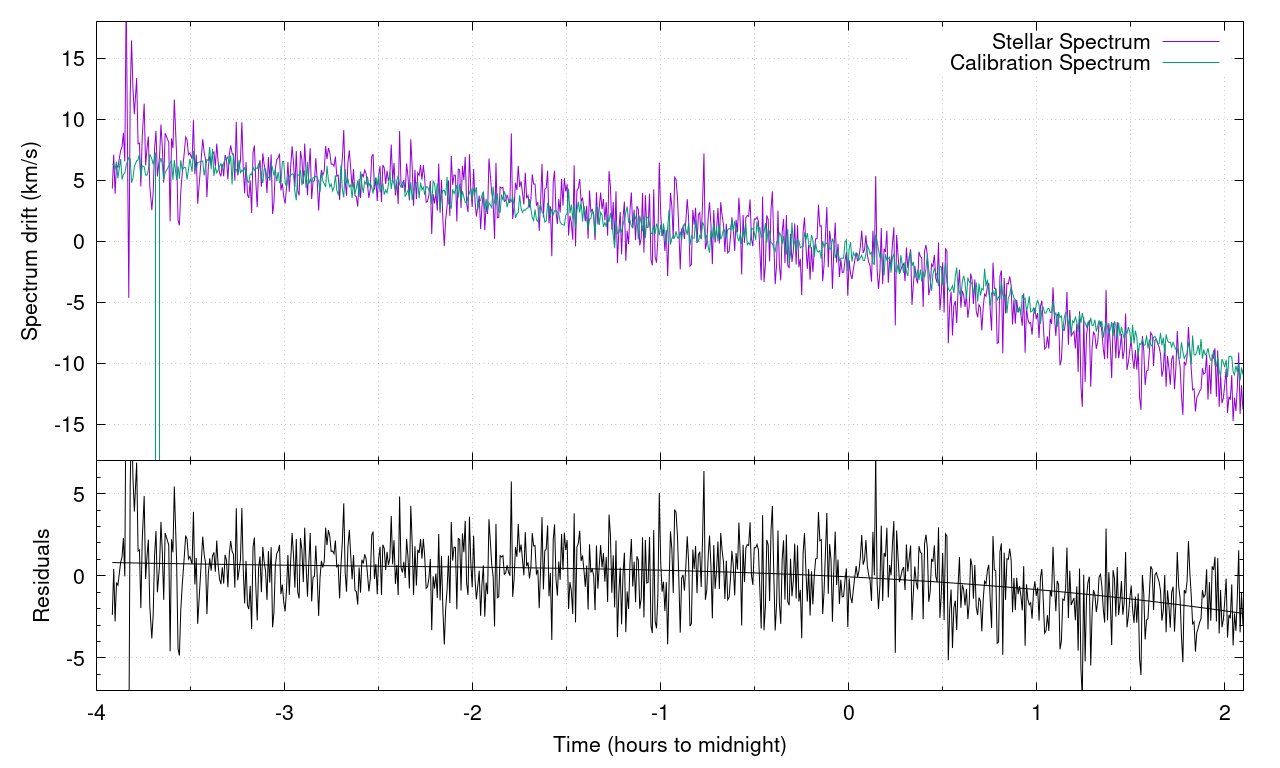}
    \caption{Calibration stability and repeatability of TauFOS. The scatter in both curves is compatible with the photon noise. A polynomial trend line fitted to the residuals has a peak to valley variation of about 3.1\,km/s.}
    \label{fig:drift}
\end{figure}

\section{Conclusions}
This contribution introduced TauFOS, a blue-optimized, fibre-fed spectrograph for the 2-meter AJT, specifically designed for a radial velocity programme targeting blue, faint binary Stars. The instrument uses a surface relief transmission grating which is a relatively new technology that allows extremely efficient gratings to be made but which has not seen a widespread use in astronomy so far.

With the limited development resources available to our small instrumentation group, we have successfully been following an incremental development approach, in the sense that the instrument and its subsystems have not been designed completely and entirely in all their details at the beginning of the project. Instead we have developed a baseline concept based on the requirements, anticipating that many details would have to be worked out on the way and accepting a provisional or even unfinished state of some components at first light.
The deficiencies and problems found during the commissioning phase will feed back into future adjustments and the second generation frontend which is currently under development.

\acknowledgments
The authors would like to thank the night assistants (M. Hartmann, F. Ludwig and C. Högner) of TLS for their support during the commissioning campaign. The development of TauFOS and the frontend were supported with funds from the State of Thuringia.
 
\bibliography{references} 
\bibliographystyle{spiebib} 

\end{document}